%% file: main.tex
\documentclass{optica-article}

\journal{opticajournal} % for journals or Optica Open

\articletype{Research Article}

\usepackage{lineno}
\usepackage{hyperref}
\usepackage{mathtools}
\usepackage{siunitx}
\usepackage{tabularray}
\usepackage{subcaption}
\usepackage{cleveref}            % load after hyperref
\crefname{figure}{Fig.}{Figs.}
\crefname{section}{Section}{Sections}
\crefname{table}{Table}{Tables}
\crefname{appendix}{Appendix}{Appendices}

\crefformat{equation}{(#2#1#3)}
\Crefformat{equation}{Equation~(#2#1#3)}   % used by \Cref at sentence start
\crefrangeformat{equation}{(#3#1#4)--(#5#2#6)}
\crefmultiformat{equation}{(#2#1#3)}{ and~(#2#1#3)}{, (#2#1#3)}{ and~(#2#1#3)}

\DeclareSIUnit\px{px}
\makeatother

\begin{document}
\frenchspacing

\title{X-Ray Holotomography with Probe Estimation using Implicit Neural Representations}

\author{Sebastian Eberle\authormark{1}, Johannes Hagemann\authormark{2}, Sami Wirtensohn\authormark{2}, Imke Greving\authormark{3}, Silja Flenner\authormark{3}, Sina Röper\authormark{3}, Johannes Dora\authormark{3}, Martin Burger\authormark{1,4}, Christian G. Schroer\authormark{1,2,5}, and Johannes Gruen\authormark{2,*}}

\address{
\authormark{1}Helmholtz Imaging, Deutsches Elektronen-Synchrotron DESY, Hamburg, Germany \\
\authormark{2}Center for X-Ray and Nano Science CXNS, Deutsches Elektronen-Synchrotron DESY, Hamburg, Germany\\
\authormark{3}Institute of Materials Physics, Helmholtz-Zentrum Hereon, Geesthacht, Germany \\
\authormark{4}Department Mathematik, Universität Hamburg, Hamburg, Germany \\
\authormark{5}Department Physik, Universität Hamburg, Hamburg, Germany
}

% use {asbstract*} to suppress the copyright line. Copyright information will be added in production

\begin{abstract*} 
X-ray near-field holotomography enables non-destructive investigation of 3D samples at nanometer-scale resolution.
To recover a 3D volume, the inverse problems of phase retrieval and tomography arise, which are commonly solved in two separate steps due to computational efficiency. Coupling both yields improved reconstruction quality since it exploits the inherent 3D consistency, but is computationally demanding on voxel grids. Within this work we overcome these limitations by using implicit neural representations (INRs), which are highly parameter efficient.
In addition, we introduce a regularization that softly couples phase shift and absorption, which yields more accurate and physically plausible reconstructions.
We furthermore include the illumination into the forward model, which allows the use of highly efficient focusing optics despite their aberrations.
Evaluation on synthetic and experimental data shows the superiority of this end-to-end approach yielding state-of-the-art results while reducing the memory demand of the 3D volume by over \qty{95}{\%}.
\end{abstract*}

%%%%%%%%%%%%%%%%%%%%%%%%%%  body  %%%%%%%%%%%%%%%%%%%%%%%%%%
\input{chapters/01_introduction}
\input{chapters/02_methods}

\input{chapters/03_results_synthetic}

\input{chapters/04_results_real}
\input{chapters/05_conclusions}

\section*{Funding}
This work was supported by the DASHH Graduate School (Grant-No.
HIDSS-0002),
the German Federal Ministry of Research, Technology and
Space (BMFTR) within the ErUM Data project CmarT (Grant-No. 13K2500189), and
the DFG (German Research Foundation) under Germany's Excellence Strategy – BlueMat: Water-Driven Materials – EXC 3120/1 – 533771286.

\section*{Acknowledgments}
We thank Sha Ni for providing the foraminiferal test, Fritz Vollrath for providing the tusk sample, Gerald Falkenberg and beamline P06 for providing the C* CRL and Frank Seiboth for providing the diamond modulator.
We acknowledge DESY (Hamburg, Germany), a member of the Helmholtz Association HGF, for the provision of experimental facilities. Parts of this research were carried out at the PETRA~III beamline P05: Proposal-IDs 20010061, 20230007. 
This research was supported in part through the Maxwell computational resources operated at DESY.
We acknowledge support
from Hi-Acts (Helmholtz Innovation Platform for Accelerator-based Technologies and Solutions).

\section*{Disclosure}
The authors declare no conflicts of interest.

\section*{Code and Data Availability}
The software underlying the results presented in this paper will be made publicly available.
The experimental data used for this publication are not publicly available at this time, but may be obtained from the authors upon reasonable request.

\newpage
\bibliography{references}

%%%%%%%%%% If preparing manually:
% \begin{thebibliography}{1}
% \newcommand{\enquote}[1]{``#1''}

% \bibitem{Zhang:14}
% Y.~Zhang, S.~Qiao, L.~Sun, Q.~W. Shi, W.~Huang, L.~Li, and Z.~Yang,
%   \enquote{Photoinduced active terahertz metamaterials with nanostructured
%   vanadium dioxide film deposited by sol-gel method,}
%   {\protect\JournalTitle{Optics Express}} \textbf{22}, 11070--11078 (2014).

% \bibitem{Optica}
% {Optica}, \enquote{{Optica Publishing Group},}
%   \url{http://www.opg.optica.org}.

% \bibitem{FORSTER2007}
% P.~Forster, V.~Ramaswamy, P.~Artaxo, T.~Bernsten, R.~Betts, D.~Fahey,
%   J.~Haywood, J.~Lean, D.~Lowe, G.~Myhre, J.~Nganga, R.~Prinn, G.~Raga,
%   M.~Schulz, and R.~V. Dorland, \enquote{Changes in atmospheric consituents and
%   in radiative forcing,} in \enquote{Climate Change 2007: The Physical Science
%   Basis. Contribution of Working Group 1 to the Fourth Assesment Report of
%   Intergovernmental Panel on Climate Change,}  S.~Solomon, D.~Qin, M.~Manning,
%   Z.~Chen, M.~Marquis, K.~B. Averyt, M.~Tignor, and H.~L. Miler, eds.
%   (Cambridge University Press, 2007).

% \end{thebibliography}
\appendix

\input{chapters/06_appendix}

\end{document}

%% file: chapters/01_introduction.tex
\section{Introduction} \label{sec:Intro}
Grand societal challenges, from health care to energy and climate, call for understanding materials and biological specimens down to their internal micro- and nanostructure.
Non-destructive 3D imaging reveals such structures which are otherwise inaccessible.
At synchrotron radiation sources such as PETRA III, nanotomography with coherent X-rays has, for instance, been used to follow the biodegradation of magnesium implant materials in situ under physiological conditions \cite{reimersDevelopmentBioreactorCoupledFlowCell2023} and to map carbon deposits inside individual industrial catalyst particles \cite{vesely3DXrayNanotomography2021}.
For such sub-micrometer features, an established technique is X-ray near-field \textit{holotomography} \cite{cloetensHolotomographyQuantitativePhase1999,nikitinXrayNanoholotomographyReconstruction2024,nikitinSingledistanceNanoholotomographyCoded2025,nikitinScalableJointXray2026} using a divergent beam created by nano-focusing optics, which allows imaging of weakly absorbing samples by using phase contrast.
Holotomography leads to the inverse problems of holographic phase retrieval and tomography.
Both reconstruction tasks suffer from severe ill-posedness as near-field phase retrieval is ambiguous and insensitive to low spatial frequencies \cite{zablerOptimizationPhaseContrast2005}, while tomography is highly sensitive to noise \cite{buzugComputedTomography2008}.\\
The typical two-step approach addresses both sub-problems independently, i.e.
it reconstructs projections from the holographic measurements, which subsequently are used to solve the tomographic problem.
For phase retrieval, there exist various approaches, differing in their optimization scheme and prior assumptions about the projections they aim to reconstruct \cite{doraArtifactsuppressingReconstructionStrongly2024,huhnFastAlgorithmsNonlinear2022}.
The projections obtained this way might lack 3D consistency due to the ill-posedness of the phase retrieval problem.\\
The benefit of coupling phase retrieval and tomography for 3D consistency was demonstrated by Kahnt \textit{et al.} \cite{kahntCoupledPtychographyTomography2019} for ptychographic measurements and by Ruhlandt \textit{et al.} \cite{ruhlandtThreedimensionalPhaseRetrieval2014,ruhlandtThreedimensionalPropagationNearfield2016}, Nikitin \textit{et al.} \cite{nikitinScalableJointXray2026}, and Liu \textit{et al.} \cite{liuJointNearFieldHolotomography2026} for holographic measurements.
Due to the formulation on a voxel grid, all methods optimize a number of parameters that increases cubically with the resolution. Hence, they are computationally expensive \cite{ruhlandtThreedimensionalPhaseRetrieval2014,nikitinScalableJointXray2026} or linearize the forward operator to simplify the problem \cite{ruhlandtThreedimensionalPropagationNearfield2016}.
We therefore aim to overcome the limitations of voxel-based representations for high-resolution holotomography.
This requires a flexible structure with strong expressivity, which stores backgrounds and smooth regions efficiently, i.e.
with fewer parameters.
To this end, we represent the object using implicit neural representations (INRs), which have been applied to image compression \cite{dupontCOINCOmpressionImplicit2021}, 3D scenes \cite{mildenhallNeRFRepresentingScenes2020, sitzmannImplicitNeuralRepresentations2020, mullerInstantNeuralGraphics2022} and inverse problems such as cone-beam computed tomography (CBCT) \cite{zhaNAFNeuralAttenuation2022, zhangDynamicConebeamCT2023}.\\
INRs have the advantage that the representation is not constrained to a certain grid and can be queried at arbitrary spatial coordinates to obtain the corresponding value of the object.
A crucial point is the choice of the network architecture.
As e.g. shown in \cite[Fig. 2(a)]{mullerInstantNeuralGraphics2022}, the inherent \textit{spectral bias} of multilayer perceptrons (MLPs) with rectified linear unit (ReLU) activation functions hampers the representation of sharp edges, which are essential in many images and physical objects \cite{rahamanSpectralBiasNeural2019}.
To overcome this issue, the focus shifted to activation functions that enable the representation of high-frequency features. Essakine \textit{et al.} \cite{essakineWhereWeStand2025} provide an extensive overview of such architectures. 
Another way is an encoding applied to the coordinates before feeding them into an MLP with ReLU activation functions.
Possible choices are a \textit{frequency encoding} as presented by Mildenhall \textit{et al.} \cite{mildenhallNeRFRepresentingScenes2020} and the \textit{hash encoding} by Müller \textit{et al.} \cite{mullerInstantNeuralGraphics2022}.
We opt for the latter due to improved efficiency allowing for fast optimization and inference.\\
These INRs have already been applied to holotomography \cite{gruenXRayNearFieldHolotomography2026}, but without a physical model of the illuminating X-ray wave field, referred to as the probe.\\
Accurate probe modeling, however, is key to using aberated focusing optics, which produce imperfect wavefronts.
Commonly, the probe is not modeled explicitly but removed by flat-field correction (FFC), which introduces errors \cite{homannValidityEmptybeamCorrection2015} that may corrupt the reconstructed projections \cite[Fig. 4]{nikitinXrayNanoholotomographyReconstruction2024}.
This motivates estimating the probe as part of the reconstruction.
Probe retrieval is well established in related techniques such as near-field ptychography \cite{stockmarNearfieldPtychographyPhase2013}, where a 2D scan of the sample with substantial overlap between scan points provides the redundancy required to retrieve the probe.
In holotomography, it has been applied using multi-distance measurements and transverse sample shifts \cite{nikitinXrayNanoholotomographyReconstruction2024,nikitinScalableJointXray2026}.
Under strong constraints on the object, probe retrieval can be successfully applied to single-distance near-field holography \cite{hagemannDivideUpdateSingleshot2017}.\\
Our proposed framework combines a memory-efficient representation of the 3D object with probe estimation. Our contributions are:
\begin{itemize}
  \item a joint reconstruction of the 3D refractive index and the probe from single-distance, single-position holotomography data, using only the holograms and empty measurements, i.e. without sample shifts, additional distances or coded apertures \cite{nikitinSingledistanceNanoholotomographyCoded2025};
  \item a regularizer \( R_{\delta,\beta} \) that softly couples phase shift and absorption via bounds on their ratio, allowing multi-material samples as an alternative to the phase-guided Bregman TV regularization of Liu \textit{et al.} \cite{liuJointNearFieldHolotomography2026};
\item a multi-scale optimization scheme that reduces the computational effort compared to \cite{gruenXRayNearFieldHolotomography2026};
\item an evaluation on synthetic data with and without structured illumination and on two experimental datasets with different focusing optics, compared to two-step baselines and a ptychotomographic reference.
\end{itemize}
We further show that the probe amplitude is recovered reliably, whereas the probe phase requires a good initialization, i.e. the redundancy from sample rotation alone is not sufficient.\\
Our method is thus a step towards reconstruction algorithms for in-situ holotomography at fourth-generation sources such as PETRA~IV \cite{schroerPETRAIVUltralowemittance2018}, where fast single-distance acquisition, structured high-flux illumination and large data volumes come together.

%% file: chapters/02_methods.tex
\section{Methods}  \label{sec:Methods}

%%%%%%%%%%%%%%%%%%%%%%%%%%%%%%%%%%%%%%%%%%%%%%%%%
\subsection{Physical Model for X-Ray Near-field Holotomography} \label{subsec:physics}
\begin{figure}
 \centering\includegraphics[width=\textwidth]{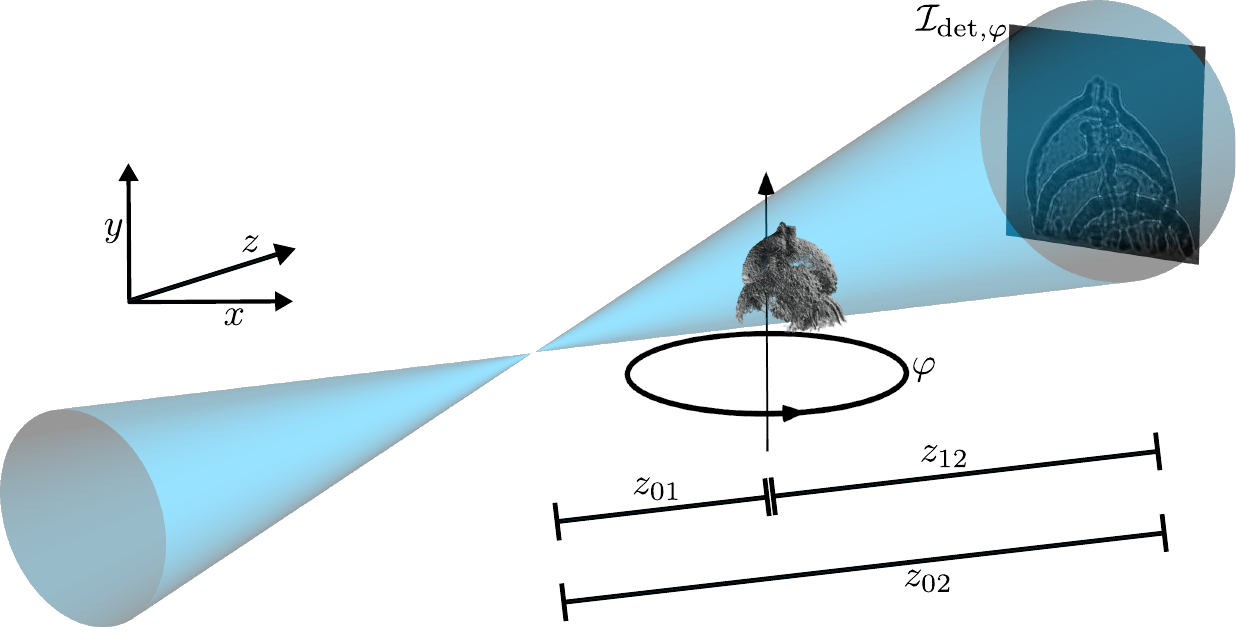}
 \caption{The setup of holotomography with the distances \( z_{01} \) between focal point and sample, \( z_{12}  \) between sample and detector, \( z_{02} \) between focal point and detector, and rotation angle \(  \varphi \).}
 \label{fig:beam}
\end{figure}

In X-ray near-field holography there exist different approaches to modeling the acquisition physics.
The geometry used throughout this work is depicted in \cref{fig:beam}.
Assuming objects with a slowly varying phase or single material, it is possible to linearize the model \cite{zablerOptimizationPhaseContrast2005}.
However, we follow the non-linear framework of Wittwer \textit{et al.} \cite{wittwerPhaseRetrievalFramework2022}, which directly reconstructs the refractive index of the object. This allows for reconstruction of samples that introduce large phase shifts without the need for phase unwrapping.
The sample is characterized via the \textit{refractive index}
\begin{equation}
  n(x,y,z) = 1 - \delta(x,y,z) + \im \beta(x,y,z),
  \label{eq:refr_idx}
\end{equation}
where $\delta, \beta \ge 0$ describe the phase-shifting and absorption properties of the material at a point $(x,y,z) \in \mathbb{R}^3$.
To simplify the notation we define the \textit{refractive object} by
\begin{equation}
  O(x,y,z) := \delta(x,y,z)  - \im \beta(x,y,z).  
\label{eq:refr_obj}
\end{equation}
We assume the sample to be sufficiently thin to describe the interaction with the coherent X-rays via a projection along the rays, which is commonly referred to as the \textit{projection approximation} \cite[ch.~2.2]{paganinCoherentXrayOptics2006}.
The wave field after the interaction of the illumination \(  \Psi_\emptyset \) with the object \( O \), also called exit wave, is given by
\begin{equation}
  \Psi_\varphi (O, \Psi_\emptyset)(x,y) = \exp \left( -\im k \int_{\ell_{\varphi,x,y}}
  O(s)
\mathrm{d}s \right)   \, \Psi_\emptyset(x,y),
\label{eq:exit_wave}
\end{equation}
with angular wave number \( k=\frac{2\pi}{\lambda} \) and wavelength \(  \lambda. \)
Here, the line of integration
\begin{equation}
  \ell_{\varphi,x,y} = \left\{  (\tilde{x},\tilde{y},\tilde{z}) \in \mathbb{R}^3: \tilde{y}=y,
    \,  \tilde{x} \cos\varphi + \tilde{z} \sin\varphi = x \right\}
\label{eq:ray_line}
\end{equation}
is the set of points of the ray hitting the detector at $(x,y)$ when the sample is rotated by $\varphi$.
\\
The illumination is modeled similarly to the object, i.e. for the incoming wave
field $\Psi_\emptyset$ we have
\begin{equation}
  \Psi_\emptyset (x,y) = A_\emptyset\left( x,y \right) \exp \left(-  \im \psi_\emptyset\left( x,y \right) \right),
  \label{eq:incoming_wave_field}
\end{equation}
where \( \psi_\emptyset \) is the phase  offset and \( A_\emptyset \) describes the amplitude of the illumination.
As the measurements in a holotomographic scan are acquired consecutively for all angles, we assume a constant probe for the whole dataset, independent of the angle $\varphi \in
[0, \pi)$. \\
The propagation of the exiting wave field $\Psi_\varphi$ to the detector is described by
the \textit{Fresnel propagator}
\begin{equation}
  \mathcal{D}_\mathrm{Fr} \left( \Psi_\varphi \right) =  \mathcal{F}^{-1} \left( \exp \left( -\mathrm{i} \pi \frac{k_x ^2 +
  k_y ^2}{\mathrm{Fr}} \right) \mathcal{F}\left( \Psi_\varphi \right)   \right), 
  \label{eq:propagation} 
\end{equation}
where  \(  \mathcal{F} \) and \(  \mathcal{F}^{-1} \) denote the \textit{Fourier transform} and its inverse, and \( k_x \) and \( k_y \) are the coordinates in the frequency domain.
The measurement \( \mathcal{I}_{\mathrm{det}, \varphi}
\) is the squared magnitude of the propagated wave field\begin{equation}
  \mathcal{I}_{\mathrm{det}, \varphi} = \left| \mathcal{D}_\mathrm{Fr}\left( \Psi_\varphi \right)  \right| ^2,
  \label{eq:measurement}
\end{equation}
i.e. the phase
information is lost.
To better capture the characteristics of the illumination, empty measurements \( \mathcal{I}_{\mathrm{det}, \emptyset} = \left| \mathcal{D}_\mathrm{Fr} \left( \Psi_\emptyset \right)  \right|^2 \) are recorded as well before and after the tomographic scan, i.e.
without the object being imaged.\\ 
The \textit{Fresnel number} \( \mathrm{Fr} \), given by
\begin{equation}
  \mathrm{Fr} = \frac{a^2}{\lambda M z_{12}},
\label{eq:Fresnel_nr}
\end{equation}
accounts for the geometry.
It depends on the characteristic feature size $a$, typically the pixel size of the detector, and the magnification $M = \frac{z_{02}}{z_{01}}$ due to the cone beam.
With \(  z_{01} \) we denote the distance between the focal point of the illumination and the sample, \(  z_{12} \) is the propagation distance between sample and detector, and \(  z_{02} \) is the sum of both, i.e. the distance between the focal point and detector.
Following the Fresnel scaling theorem \cite{paganinCoherentXrayOptics2006}, the divergent cone-beam geometry is treated as an equivalent parallel-beam geometry with the effective pixel size \( a/M \) and the effective propagation distance \( z_{12}/M \), which is reflected in \cref{eq:Fresnel_nr}.\\
After describing the physics underlying the acquisition process, we shift the focus to the phase retrieval problem with a probe \( \Psi_\emptyset \).
A common simplification to account for its effects is the so-called \textit{flat-field correction} (FFC), which is also referred to as empty-beam correction \cite{hagemannReconstructionWaveFront2014}.
It assumes
\begin{align}
  \left|  \mathcal{D}_\mathrm{Fr} \left( \exp \left( -\mathrm{i} k \int_{\ell_{\varphi,x,y}} O(s) \mathrm{d}s \right)  \right) \right|^2 &\approx \frac{\mathcal{I}_\mathrm{det, \varphi}}{\mathcal{I}_\mathrm{det, \emptyset}}  \label{eq:ffc}
\end{align}
which is valid for a sufficiently smooth (slowly varying) probe relative to the object's feature size.
Applying FFC to data with a spatially varying illumination results in reconstructions that suffer from artifacts \cite{nikitinXrayNanoholotomographyReconstruction2024}.
An error estimate and background on the validity of FFC can be found in \cite{homannValidityEmptybeamCorrection2015}.
In \Cref{sec:results_syn} we will see why accurate modeling of the physics is required and in which cases flat-field correction is insufficient.

\subsection{Implicit Neural Representations with Multiresolution Hash Encoding} \label{subsec:INRs}
\begin{figure}
 \centering\includegraphics[width=\textwidth]{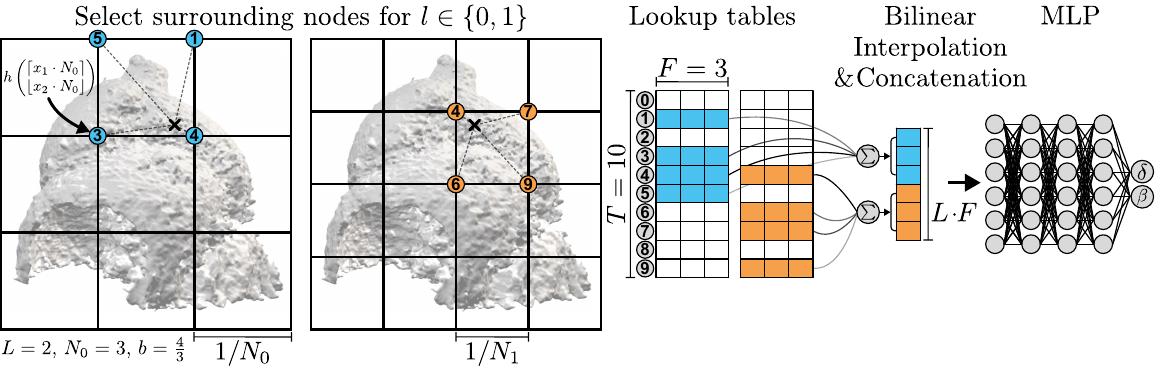}
 \caption[Illustration of the used architecture.]{
   Illustration of a forward pass through the architecture.
   First, we obtain the 4 surrounding vertices which are hash encoded by \cref{eq:hash_encoding} for the different levels.
   The corresponding entries in the lookup table are then weighted by the proximity to \( x \) and summed up to obtain the input for the MLP, which yields the predicted values of the refractive object \cref{eq:refr_obj} at position \( x. \) 
}
 \label{fig:hash_encoding}
\end{figure}

The idea behind INRs is to overcome the large memory requirement of pixel or voxel representations when aiming for a high resolution as well as being independent of grids.
For the holotomography setting fast training as well as high expressivity are fundamental in the choice of the architecture.
Hence, we adopt the configuration proposed by Müller \textit{et al.} \cite{mullerInstantNeuralGraphics2022}, which has already been applied to the related inverse problems of CBCT \cite{ zhaNAFNeuralAttenuation2022} and holotomography without probe retrieval \cite{gruenXRayNearFieldHolotomography2026}.\\
The object is encoded \textit{spatially} using grids with levels \( 0, \dots, L-1 \) (coarse to fine) for multiple resolutions, as depicted in \Cref{fig:hash_encoding} for two grids in 2D for simplicity.
The extension to 3D is straightforward, i.e.
we have eight surrounding nodes and then interpolate trilinearly before feeding the encoded \( x \) to the MLP.
A forward pass through the architecture is started by relating the coordinate \( x \in \left[ 0, 1 \right]^3  \) to its surrounding nodes which are 
\[
\left\{  \hat{x}  \in  \mathbb{N}^3: \hat{x} _i \in \left\{ \left\lfloor x_i \cdot N_l \right\rfloor, \left\lceil x_i \cdot N_l \right\rceil \right\}  \right\},   
\]
with \( N_l \) being the number of vertices in one dimension per level \( l \).
For coarser grids with fewer nodes the capacity of the lookup table is sufficient, but as soon as the number of nodes exceeds the table size \( T \), i.e. \( \left( N_l \right) ^3 > T \), we use a hash encoding 
\begin{equation}
  \begin{aligned}
    h \colon \mathbb{N}^3 &\to \{0, \ldots , T-1 \} \\
    \hat{x} &\mapsto  \left(  \bigoplus_{i=1}^{3} \hat{x}_i \hat{\pi}_i  \right) \mod T 
  \label{eq:hash_encoding}
  \end{aligned}
\end{equation}
and lose injectivity in favor of computational efficiency.
By \( \bigoplus \) we denote the bit-wise XOR operation, by choosing \( \hat{\pi}=\begin{pmatrix} 1, \ 2\;654\;435\;761, \ 805 \;459 \;861 \end{pmatrix}\) we decorrelate the dimensions.
After mapping the nodes to \(  \{0, \ldots, T-1\}   \) we get the corresponding entries in the lookup table for all surrounding nodes and interpolate trilinearly to account for locality.
The concatenated input of all levels is then fed into the four-layer MLP, which outputs a prediction of \(  \delta  \) and \(  \beta  \) at coordinate \( x \).
For the hidden layers the \textit{LeakyReLU} function is used as activation, while the output layer is activated by the \textit{Squareplus} function \cite{barronSquareplusSoftplusLikeAlgebraic2021} to ensure non-negativity and comply with physical constraints. \\
When \( \left( N_0\right)^3 \ll T \ll \left( N_{0}\cdot b^{L-1} \right)^3 \) the unique mapping on the first levels and the different collisions on the higher levels make this representation robust by stochastic arguments.
To handle the occurring collisions, we utilize the MLP \cite{mullerInstantNeuralGraphics2022}.
Due to the large difference in grid size the architecture is capable of representing sharp edges and fine details as well as flat or smooth background regions, and overcomes the spectral bias efficiently.

%%%%%%%%%%%%%%%%%%%%%%%%%%%%%%%%%%%%%%%%%%%%%%%%%
\subsection{Optimization} \label{subsec:Optimization}
\begin{figure}
 \centering\includegraphics[width=\textwidth]{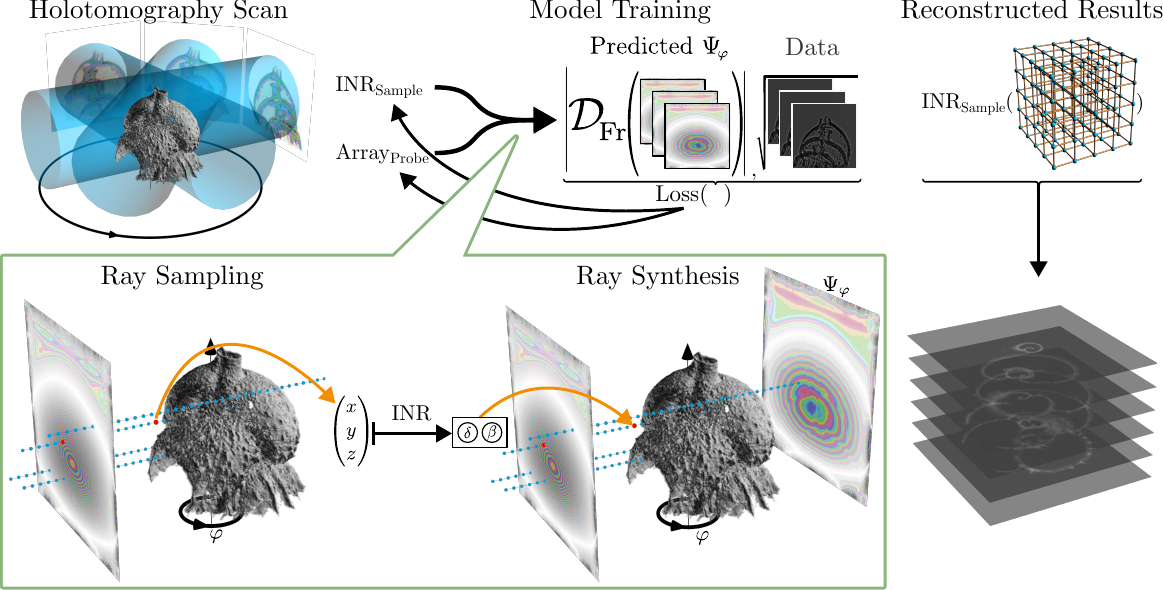}
 \caption{
  The training scheme.
  After acquisition of the holotomographic dataset (top left), we use the INR and the array modeling the probe to obtain the exiting wave field which we propagate and compare to the data. All parameters are updated in gradient steps by minimizing the loss (center).
  After training, the INR can be queried at a grid to get a 3D volume (right).
}
 \label{fig:training_scheme}
\end{figure}

We represent the 3D sample \( O \) as an INR (see \cref{subsec:INRs}) and the incoming wave field \( \Psi_\emptyset \) as an \( n \times n \) array and optimize all parameters jointly by minimizing the loss function
\begin{equation}
  \begin{aligned}
   L(O_\mathrm{pred}, \Psi_\mathrm{pred}, \mathcal{I}_{\mathrm{det}, \varphi}, \mathcal{I}_{\mathrm{det}, \emptyset}) =  & \left\| 
   \sqrt{\mathcal{I}_{\mathrm{det}, \varphi}} 
   - \left|  \mathcal{D}_\mathrm{Fr}\left( \Psi_\varphi \left( O_\mathrm{pred}, \Psi_\mathrm{pred} \right) \right) \right|  \right\|_{L_{2}}^2 \\ 
   & + \alpha_{1} \mathrm{D}_\mathrm{Probe} \left( \left| \mathcal{D}_\mathrm{Fr}\left( \Psi_\mathrm{pred} \right) \right| , \sqrt{ \mathcal{I}_{\mathrm{det}, \emptyset } }  \right) +  \alpha_{2} R_{1}(O_\mathrm{pred})  , 
  \end{aligned}
  \label{eq:loss_fct}
\end{equation}

where
\begin{itemize}
  \item \( O_\mathrm{pred} \) is the prediction of the refractive object
  \item \( \Psi_\mathrm{pred} \) is the predicted incoming wave field
  \item \( \mathcal{I}_{\mathrm{det}, \varphi} \) is the measured hologram for angle \( \varphi \)
  \item \( \mathcal{I}_{\mathrm{det}, \emptyset} \) is the empty measurement, i.e.
  without object
\item \( \mathrm{D}_\mathrm{Probe} \) is the data fidelity of the predicted empty beam
  \item \( R_{1} \) regularizes the object (details in \cref{subsec:details_regularization}).
\end{itemize}
The data fidelity term of the probe \(  \mathrm{D}_\mathrm{Probe} \) includes all \( m \) empty measurements (typically \( m=100 \)) and reads 
\begin{equation}
  \mathrm{D}_\mathrm{Probe} = \mathrm{mm}_\omega  \left( \left( \left\| \sqrt{ \mathcal{I}_{\mathrm{det}, \emptyset } }_j - \left| \mathcal{D}_\mathrm{Fr}\left( \Psi_\mathrm{pred} \right) \right| \right\|  \right)_{j=1}^m \right).
  \label{eq:DF_probe}
\end{equation}
The \textit{mellowmax} function by Asadi and Littman \cite{asadiAlternativeSoftmaxOperator2017} given by
\begin{equation}
  \mathrm{mm}_\omega (p) = \frac{\log \left( \frac{1}{m} \sum_{j=1}^{m} \exp (\omega \cdot p_j) \right) }{\omega},
  \label{eq:mellowmax}
\end{equation}
is a smooth approximation of the minimum function for \( \omega \to -\infty \), i.e.
it enforces similarity to one of the recorded empty measurements.
This approach is chosen due to the known temporal changes of the illumination \cite{jailinUseFlatfieldsTomographic2017}, which lead to artifacts, and allows the probe to be more flexible.
For the experiments a value of \( \omega=-10 \) was chosen.\\
The probe estimation in our experimental setup is not trivial and depends on the initialization as we shall see in \cref{subsec:tusk}.
For the amplitude \(  A_\emptyset \), we can use the backpropagated mean of all empty measurements \( \mathcal{I}_{\mathrm{det}, \emptyset} \), but for the phase offset \( \psi_\emptyset \) there is no such possibility, hence it will be initialized with zeros.
Further prior knowledge or an improved initialization would make the probe estimation more robust.\\
As optimizers we use \textit{AdamW} for the INR parameters as it has some stabilizing effect on the training by decaying the model parameters in every step \cite{loshchilovDecoupledWeightDecay2019}. 
For the probe, weight decay would pull the pixel values towards zero.
Therefore, we use \textit{Adam} \cite{kingmaAdamMethodStochastic2017}.  \\
An illustration of the physical modeling required for training can be found in \Cref{fig:training_scheme}.
\\
For the hyperparameters in the loss function, \(  \alpha_{1} \) has to be chosen large enough, such that probe and sample are separated and therefore should be weighted more strongly than the data fidelity, i.e. \( \alpha_{1} > 1 \).
When choosing \( \alpha_{2} \), there is a trade-off between the bias introduced by these regularizers and their positive effect on the reconstructions, therefore the choice is not trivial and depends on the quality of the measurements and the structure of object and probe.
Regularization strategies we apply in the following include \( L_{1}, L_{2} \) and \(  TV \) regularization, as well as the term
\begin{equation}
R_{\delta,\beta} (O) = \left\| \left| \frac{\delta}{\beta} \right| - \min \left(  b, \left| \frac{\delta}{\beta} \right| \right)  \right\|_{L_2} +  \left\| \left| \frac{\beta}{\delta} \right| - \min \left(   \frac{1}{a}, \left| \frac{\beta}{\delta} \right| \right) \right\|_{L_2}, 
  \label{eq:db_regularization}
\end{equation}
which supports an explicit connection between the phase shift and absorption of the object \(  O  \).
The first term vanishes as long as \( \left| \frac{\delta}{\beta} \right| \le b \) and increases linearly the larger \( \left| \frac{\delta}{\beta} \right| \) gets, the second term acts similarly on \( \left| \frac{\beta}{\delta} \right| \).
The values \( a, b \in \mathbb{R} \) are chosen such that we expect \( \frac{\delta}{\beta} \in \left[ a,b \right]  \) depending on the known materials and the X-ray energy. Unlike single-material approaches \cite{villanueva-perezContrasttransferfunctionPhaseRetrieval2017}, this still allows for different materials.
In the computations, we add a small \( \varepsilon =  \) \num{1e-5} to \( \delta \) and \( \beta \) before calculating \( R_{\delta,\beta} \) to avoid numerical instabilities in the divisions without affecting the background.
\\
In the optimization process we update all parameters after the loss is evaluated for one angle.
To this end, we sample \( n \cdot  n \) rays (\(  n^3 \) points) which are projected and propagated to compare them to the measurements \( \mathcal{I}_\mathrm{det} \in \mathbb{R}^{n \times n} \).
As this becomes extremely memory-demanding for highly resolved data, we limit the number of rays for which we store gradients to update the INR to \( C_\mathrm{VRAM} \approx 8000 \).
The progress for large \(  n \) is still slow for two reasons.
First, we scale the number of points on the ray according to the resolution, i.e. \( \left| \ell_{x,y,\varphi} \right| = n  \).
Second, only \( C_\mathrm{VRAM} \) of the \(  n^2 \) rays (below 1\% for \( n>1000 \)) are used to update the INR.
A multi-scale approach similar to \cite{doraArtifactsuppressingReconstructionStrongly2024,nikitinScalableJointXray2026} accelerates the optimization considerably.
Especially the reconstruction of large structures, i.e.
low spatial frequencies and separation between object and background works well on lower resolutions.\\
To make the training more stable, we use gradient clipping with which we limit the gradient norm to five times the median of the 100 previous gradient norms. Additionally, we use a learning rate scheduler that halves the step size when the loss does not decrease anymore and stops if the learning rate reaches \( 10^{-7} \).
\\
Our implementation relies on \textit{PyTorch} and \textit{tiny-cuda-nn} \cite{paszkePyTorchImperativeStyle2019, tiny-cuda-nn}.

%% file: chapters/03_results_synthetic.tex
\section{Results on Synthetic Data} \label{sec:results_syn}

Since the reconstruction quality can hardly be verified in real measurements, a synthetic experiment with ground truth is crucial for evaluation. Simulated data furthermore eliminate typical uncertainties of real experiments, such as vibrations, shifts, variations in the illumination, or imprecisions in the setup's geometry.
Hence, we will first present a simulated experiment with and without structured illumination to see the effect of flat-field correction and probe estimation as well as general benefits of end-to-end reconstruction.

\subsection{Simulated Experiment} \label{subsec:results_syn_experiment}
\begin{figure}
    \centering
    % Row 1
    \includegraphics[width=\textwidth]{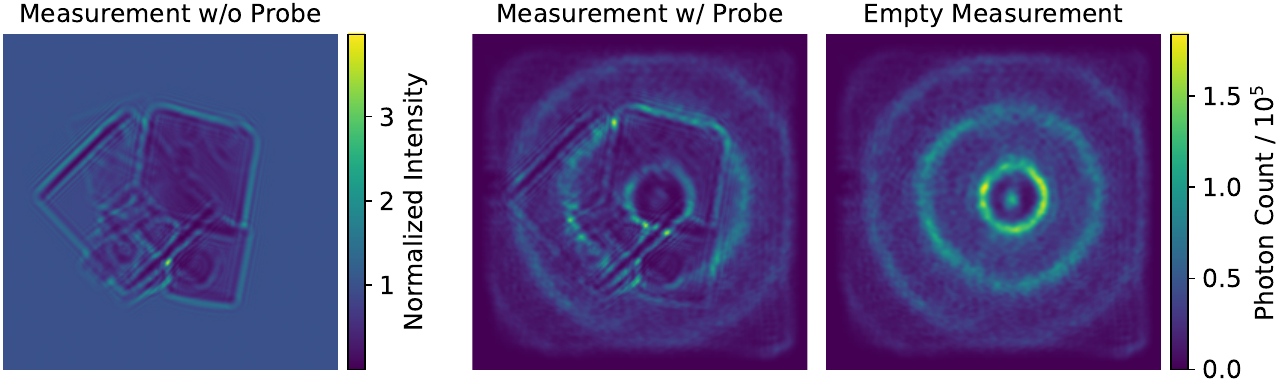}

    \caption{
      Simulated measurements for the synthetic experiments.
      On the left, the measurements are obtained without simulating a structured illumination.
      The center image shows a measurement at the same angle $\varphi$ with probe included. At the right the corresponding empty measurement is displayed, i.e. without object in the beam. }
    \label{fig:syn-measurements}
\end{figure}

For this first evaluation, a synthetic multi-material sample is used, which is described in detail in \cref{subsec:app_synthetic}.
In the synthetic acquisition process, the parameters are comparable to those of the experiments presented in \cref{sec:results_real}.\\
The distances \( z_{01}=~\)~\qty{0.3}{\m} and \( z_{02}=~\)~\qty{19.702}{\m} lead to a magnification of \( M = 65.67 \).
Together with a pixel size of \qty{13}{\um} on a \qty{1024}{\px}~\(\times\)~\qty{1024}{\px} detector and an X-ray energy of \qty{17}{\keV} we obtain a Fresnel number of \num{1.819e-3}.
For a realistic simulation we assume Poisson noise on the measurements.\\
The experiments were conducted with and without structured illumination (details in \cref{subsec:app_synthetic}), where the second corresponds to a perfectly working flat-field division in \cref{eq:ffc}.\\
Simulated holograms for the two cases as well as an empty measurement can be found in \cref{fig:syn-measurements}.
The projection of the object leading to these measurements can be found in \cref{fig:syn-proj-no_probe} on the left.\\
The reconstructions obtained by the INR-based approach presented here are compared to two state-of-the-art two-step reconstruction methods.
The Python package HoToPy \cite{Lucht2025_hotopy} is used for the TikhonovTV (TikTV) method \cite{huhnFastAlgorithmsNonlinear2022} and Holowizard \cite{dora_2026_holowizard} for the artifact-suppressing reconstruction method (ASRM) \cite{doraArtifactsuppressingReconstructionStrongly2024}.
Both phase retrieval algorithms were combined with filtered backprojection (FBP) to obtain 3D volumes in the second step.
The TikhonovTV method only converged when applying a \textit{single-material constraint}, i.e. a fixed ratio between phase shift \(  \delta \) and absorption \( \beta \).
This strong prior, physically incorrect for this sample, leads to a fast convergence of the reconstruction algorithm.
For this synthetic sample, the total variation regularization is very suitable as all objects apart from the Gaussians have a constant density.\\
To assess the quality of the different reconstructions obtained, Peak Signal-to-Noise Ratio (PSNR), Structural Similarity Index (SSIM) \cite{zhouwangImageQualityAssessment2004}, and Learned Perceptual Image Patch Similarity (LPIPS) \cite{zhangUnreasonableEffectivenessDeep2018} scores were computed on normalized images, i.e.
after scaling them to \( \left[ 0,1\right]^{n \times n} \).
On the phase images we considered the element-wise absolute value to this end.
For the LPIPS score which we applied with an AlexNet as backbone, color images were mimicked by repeating the images across all three color channels.

\subsection{Results} \label{subsec:results_syn_results}
\begin{figure}
  \centering
  % Row 1
  \includegraphics[width=\textwidth]{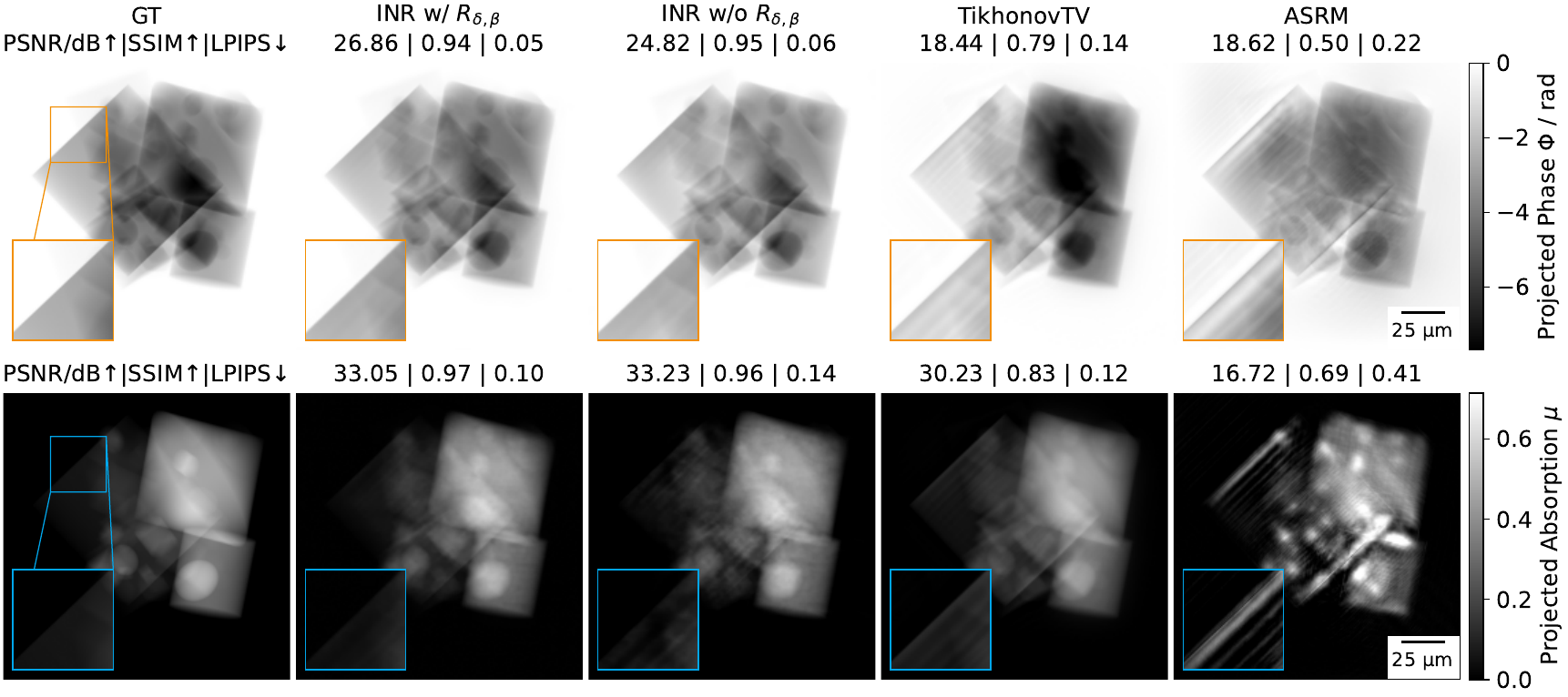}

  \caption{Projections reconstructed from simulated data without structured illumination.\\
  The performance metrics show that the 3D consistent INR reconstructions come closest to the ground truth (GT) with a slight advantage of the model trained with \( R_{\delta,\beta} \) \cref{eq:db_regularization}.\\
  Both two-step approaches show fringe artifacts on the edges of the large cylinder (see inset).}
  \label{fig:syn-proj-no_probe}
\end{figure}
\begin{figure}
  \centering
  % Row 1
  \includegraphics[width=\textwidth]{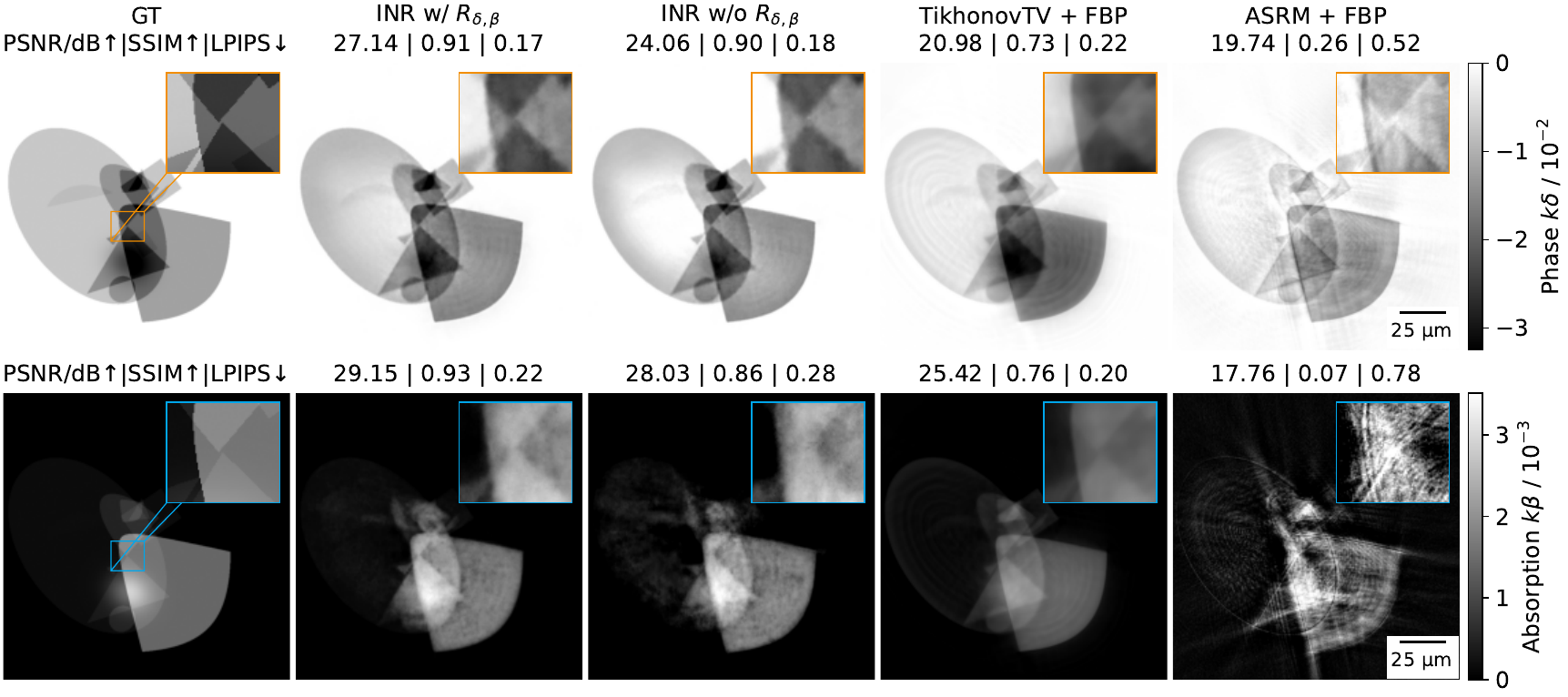}

  \caption{Center slices reconstructed from simulated data without structured illumination.\\
  The superiority of the 3D consistent INR reconstruction trained with \( R_{\delta,\beta} \) from \cref{eq:db_regularization} becomes best visible in the center of the large ellipse (top left), where it reconstructs the low frequencies best.
  The two-step approaches show less pronounced details and also suffer from artifacts which might come from inconsistent projections.}
  \label{fig:syn-sli-no_probe}
\end{figure}
The first evaluation will focus on the effect of the additional regularizer \( R_{\delta,\beta} \) for an INR-based object representation, and is done on the synthetic data without structured illumination.
Visually, the projections in \cref{fig:syn-proj-no_probe} show similar results for both INR-based methods, which both yield a strong improvement compared to the two-step approaches, which show fringe artifacts.
Investigating a single slice (\cref{fig:syn-sli-no_probe}) shows the advantage of the proposed regularization.
We see that the reconstructions of the phase differ in the center of the top-left ellipse with a clear advantage for the INR reconstruction with \(  R_{\delta,\beta} \).
As edges in the phase give the strongest signal in near-field holography \cite{paganinCoherentXrayOptics2006}, their reconstruction works well.
But the low-frequency information which is crucial for the center of the ellipse is encoded in the absorption.
For better understanding we consider the linearized regime, where the absorption is transferred by a cosine and phase by a sine of the squared spatial frequency \cite{zablerOptimizationPhaseContrast2005}.
Hence, a coupling of \( \delta \) and \( \beta \) that reflects the diversity of materials improves the reconstruction, without being as restrictive as the single-material constraint of TikhonovTV.
The accurate absorption reconstruction of the INR without \( R_{\delta,\beta} \) might come from the implicit coupling in the INR's architecture.\\
These observations are confirmed by the metrics in \cref{fig:syn-proj-no_probe,fig:syn-sli-no_probe} and the 3D metrics in \cref{tab:syn-metrics-3D} (left).
\begin{table}[htbp]
  \caption{Comparison of PSNR and SSIM evaluated on the full 3D volume, i.e. \( 1024^3 \) voxels after normalizing the values to unit range. Left: We compare the influence of the regularizer $R_{\delta, \beta}$ against the baselines of TikhonovTV (TikTV) and ASRM combined with filtered backprojection (FBP) in an experiment without structured illumination. Right: Structured illumination included in the experiment and comparing probe estimation with the flat-field correction (FFC) approach. The INRs are optimized with \( R_{\delta, \beta} \) included in the loss.\\
  The INR-based approaches show a better performance compared to the established approaches, as indicated by the green cells for the best result per column.}
  \label{tab:syn-metrics-3D}
  \centering
  \footnotesize
  \begin{subtable}{0.45\linewidth}\centering
    \begin{tblr}{
        colsep = 4pt,
        cell{1}{2} = {c=2}{c},
        cell{1}{4} = {c=2}{c},
        cell{3}{2} = {bg=green!20},
        cell{3}{3} = {bg=green!20},
        cell{4}{3} = {bg=green!20},
        cell{3}{4} = {bg=green!20},
        cell{3}{5} = {bg=green!20},
        hline{3},
        vline{2},
        vline{4}
      }
                             & Phase &      & Absorption &      \\
    Method                     & PSNR  & SSIM & PSNR       & SSIM \\
    INR w/ $R_{\delta,\beta}$  & 36.58 & 0.97 & 33.91      & 0.98 \\
    INR w/o $R_{\delta,\beta}$ & 34.42 & 0.97 & 33.25      & 0.97 \\
    TikTV + FBP                & 22.44 & 0.83 & 22.32      & 0.84 \\
    ASRM + FBP                 & 23.24 & 0.46 & 24.87      & 0.27
  \end{tblr}
  \centering
\end{subtable}
\hfill
\begin{subtable}{0.53\linewidth}\begin{tblr}{
    colsep = 4pt,
    cell{1}{2} = {c=2}{c},
    cell{1}{4} = {c=2}{c},
    cell{3}{2} = {bg=green!20},
    cell{4}{3} = {bg=green!20},
    cell{3}{4} = {bg=green!20},
    cell{3}{5} = {bg=green!20},
    hline{3},
    vline{2},
    vline{4}
  }
                         & Phase &      & Absorption &      \\
  Method                 & PSNR  & SSIM & PSNR       & SSIM \\
  INR w/ probe estimation & 34.52 & 0.88 & 33.42      & 0.97 \\
  INR w/ FFC             & 31.53 & 0.91 & 30.62      & 0.93 \\
  TikTV + FBP w/ FFC     & 22.33 & 0.79 & 22.14      & 0.79 \\
  ASRM + FBP w/ FFC      & 22.94 & 0.64 & 25.34      & 0.63
\end{tblr}
\end{subtable}
\end{table}\\
\begin{figure}
  \centering
  % Row 1
  \includegraphics[width=\textwidth]{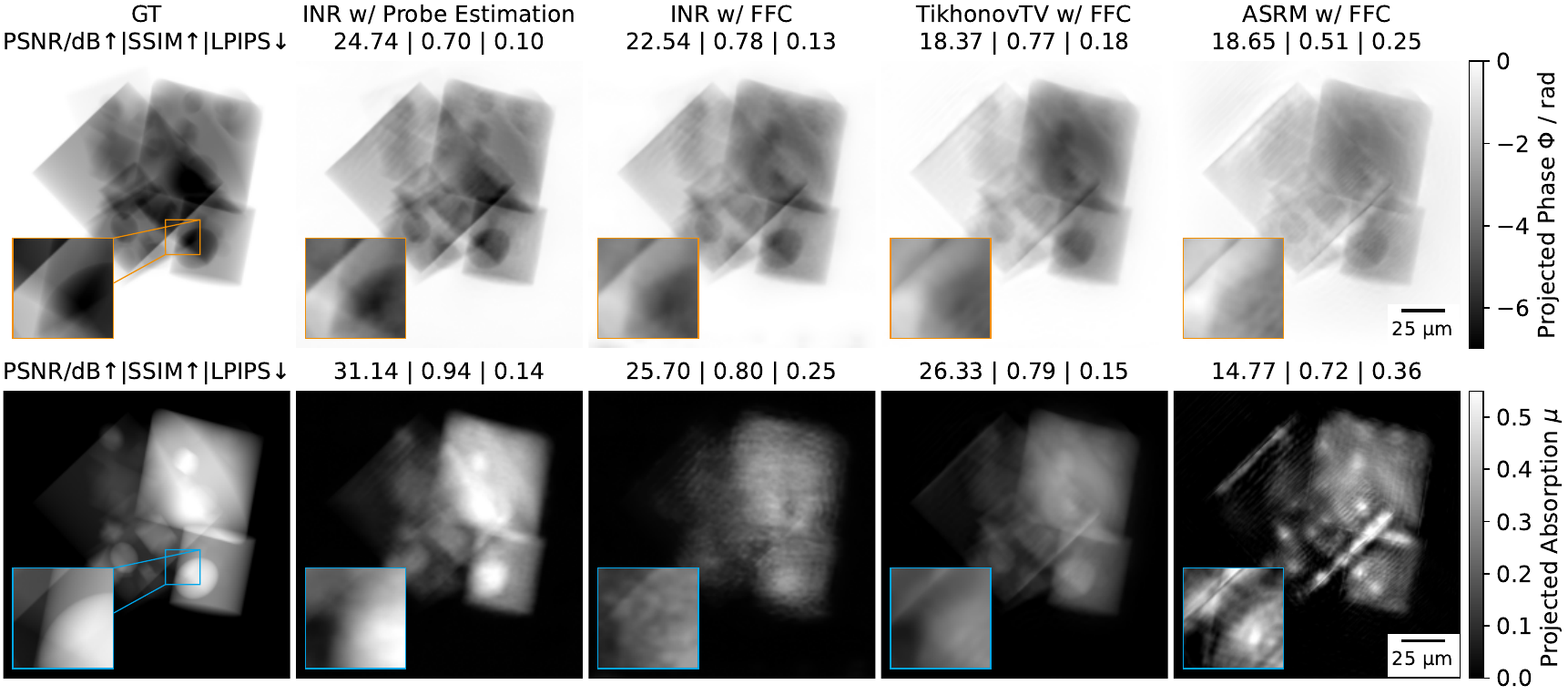}
  \caption{Projections reconstructed from simulated data with structured illumination.\\
    PSNR and LPIPS show the superiority of the 3D consistent INR reconstruction with probe estimation.
  The different performances in the SSIM are due to a high background sensitivity, which dominates the mean.
  Adding probe estimation yields a much better reconstructed absorption.
  Both two-step approaches show artifacts along the edges of the large cylinder (top left).}
  \label{fig:syn-proj-probe}
\end{figure}
\begin{figure}
  \centering
  % Row 1
  \includegraphics[width=\textwidth]{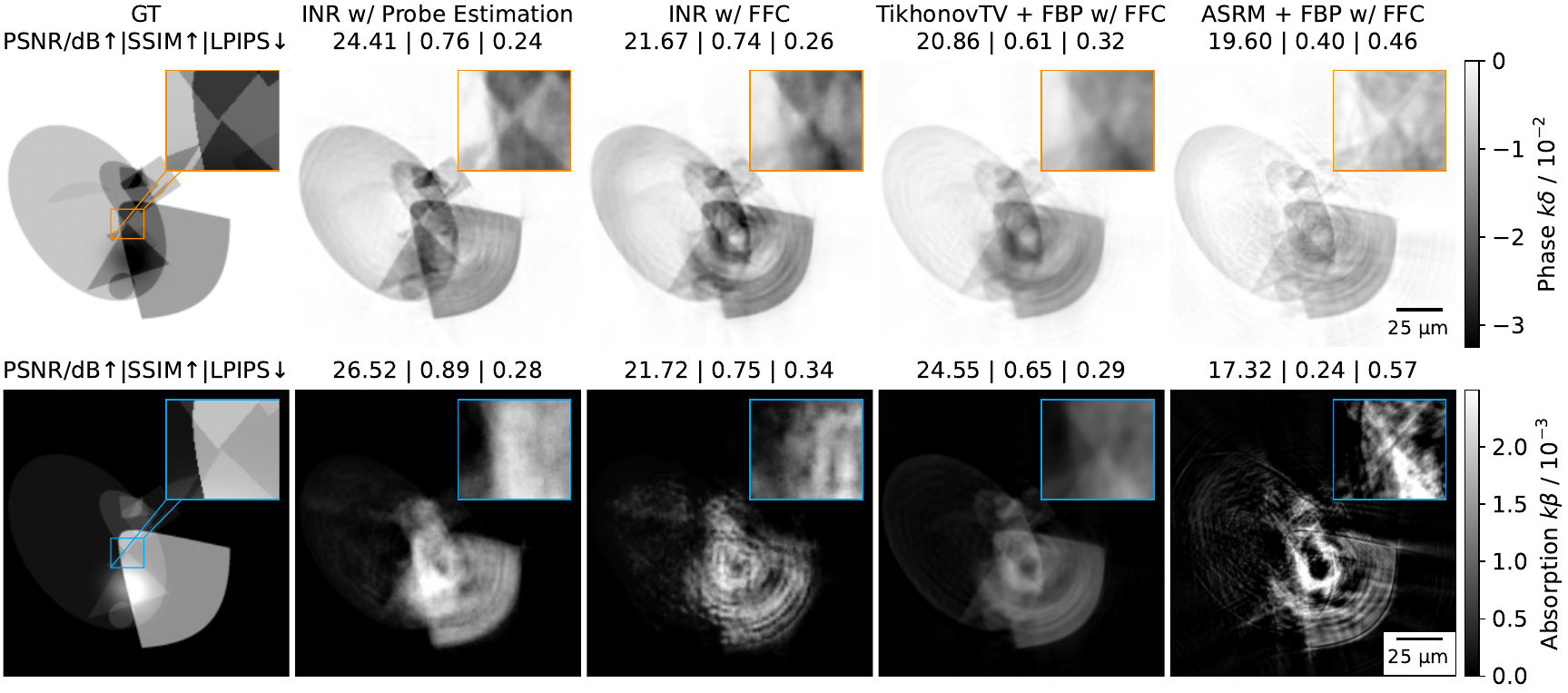}

  \caption{Center slices reconstructed from simulated data with structured illumination.\\
    Performance metrics and the absence of artifacts show the superiority of the 3D consistent INR reconstruction with probe estimation.
  Among the reconstructions based on flat-field corrected (FFC) data which suffer from artifacts around the center of rotation, the INR-based approach still retrieves the most accurate phase reconstruction.}
  \label{fig:syn-sli-probe}
\end{figure}
By including structured illumination in the simulation we investigate the effect of estimating the probe compared to the flat-field correction approach.
The projections in \cref{fig:syn-proj-probe} show reduced fringe artifacts for the 3D consistent INR-based reconstructions in the phase with a slight advantage for the INR with probe estimation, which shows the most reliable absorption reconstruction.
In \cref{fig:syn-sli-probe} we see artifacts around the rotation axis for all reconstructions on flat-field corrected data, which are not present in the INR-based reconstruction with probe estimation.
Compared to the simulated experiment without structured illumination, the results get slightly worse, which can be explained by the increased problem complexity when estimating the probe or the loss in data quality due to the imperfections of the FFC.
In \cref{tab:syn-metrics-3D} on the right we see the PSNR and SSIM evaluated on the full 3D volume which aligns with our interpretations.

\begin{figure}
  \centering
  % Row 1
  \includegraphics[width=\textwidth]{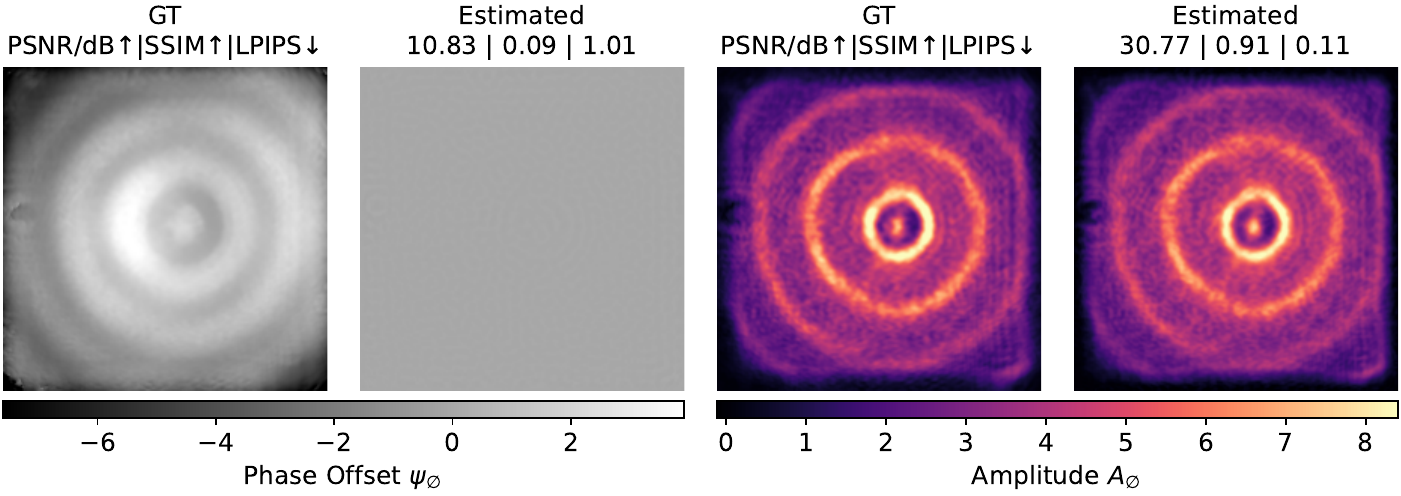}

  \caption{Ground truth and reconstructed illumination from the experiments on synthetic data.
  We initialized the estimated phase with zeros, the amplitude with backpropagated empty measurements.
  The amplitude can be retrieved very well contrary to the phase.
  }
  \label{fig:syn-probe-reco}
\end{figure}

Looking at the reconstructed probe in \cref{fig:syn-probe-reco} we see that the phase stays close to the initialization with zeros, while the amplitude comes close to the ground truth underlying the simulations.
The problems in the phase reconstruction are due to the intensity-only empty measurements \( \mathcal{I}_{\mathrm{det},\emptyset} \) which constrain the probe's phase only weakly.
The redundancy coming from the rotation of the sample seems to be insufficient in this joint optimization formulation.
Potentially, translations similar to ptychographic data acquisition or the method presented by Nikitin \textit{et al.} \cite{nikitinXrayNanoholotomographyReconstruction2024}, which also used multi-distance measurements, would help.\\
The reconstructions run approximately \qty{5}{\hour} for the INRs, the TikhonovTV reconstructions take below \qty{0.15}{\s}, while ASRM needs in average \qty{9.9}{\s} per projection.
The tomographic reconstruction added another \qty{7}{\s}, yielding a total reconstruction time of \qty{1}{\min} for TikhonovTV and roughly one hour for ASRM.
All experiments were conducted on a single NVIDIA RTX PRO 6000 GPU.\\
The reconstructed 3D volumes with \( 1024^3 \) voxels have a memory footprint of \qty{16}{\gibi\byte} while the INR parameters are stored in \qty{377}{\mega\byte}, which yields a compression of over \qty{97}{\%}.

%% file: chapters/04_results_real.tex
\section{Results on Experimental Data} \label{sec:results_real}
In this section, the evaluation of our approach is extended to two datasets measured at the PETRA~III beamline P05, located at DESY (Hamburg, Germany), operated by Helmholtz-Zentrum Hereon.
Both experiments use the setup depicted in \cref{fig:beam}, but with different focusing optics, which place different demands on the algorithms.
The first experiment uses a Fresnel zone plate as described in \cite{flennerHardXrayNanoholotomography2020}, which forms a wavefront with only minor aberrations. Therefore, flat-field correction \cref{eq:ffc} is applicable in this case. This allows for comparison with two-step baseline algorithms without probe modeling.
For the second experiment in \cref{subsec:tusk}, diamond compound refractive lenses (CRLs) were used to focus the beam \cite{wangDiamondXrayLens2025}, combined with a diamond modulator.
The resulting strongly structured probe violates the assumptions of flat-field correction and requires physical modeling of the illumination.
\subsection{Foraminiferal Test} \label{subsec:foraminifera}
The sample used in this experiment is the test of a foraminifera, a single-celled marine organism, from sediments of the Gulf of Oman in the northwestern Arabian Sea, whose environmental setting is described in \cite{burdanowitzDistinctOxygenationModes2024}.
Foraminiferal tests record past ocean conditions in their geochemistry and morphology, and 3D measurements of their wall thickness and pore patterns are used to reconstruct paleoenvironments \cite{niMorphologicalInsightsBenthic2025}.
The sample was measured using a Fresnel zone plate (FZP) to focus the beam, with a beamstop put downstream of the FZP as presented by Flenner \textit{et al.}~\cite{flennerHardXrayNanoholotomography2020}.
To reconstruct the object, the same approaches as in \cref{sec:results_syn} are used.
We have two INR-based approaches, with one reconstructing the probe as well.
The other INR-based reconstruction and the baseline algorithms TikhonovTV \cite{huhnFastAlgorithmsNonlinear2022,Lucht2025_hotopy} and ASRM \cite{doraArtifactsuppressingReconstructionStrongly2024} (combined with FBP) act on flat-field corrected data. 

\subsubsection{Experiment} \label{subsubsec:fora_experiment}
The holotomographic dataset contains measurements at 1584 angles over \( 180^\circ \), from which only every 4th angle is used.
With $z_{01} = \qty{60}{cm}$ and $z_{02} = \qty{19.145}{m}$, the magnification is \num{31.9}, giving an effective pixel size of \qty{0.2}{\um} in the object.
Together with the used X-ray energy of \qty{17}{\keV}, this yields a Fresnel number of \num{9.79e-4}.

\subsubsection{Results} \label{subsubsec:fora_results}
\begin{figure}
    \centering
    % Row 1
    \includegraphics[width=\textwidth]{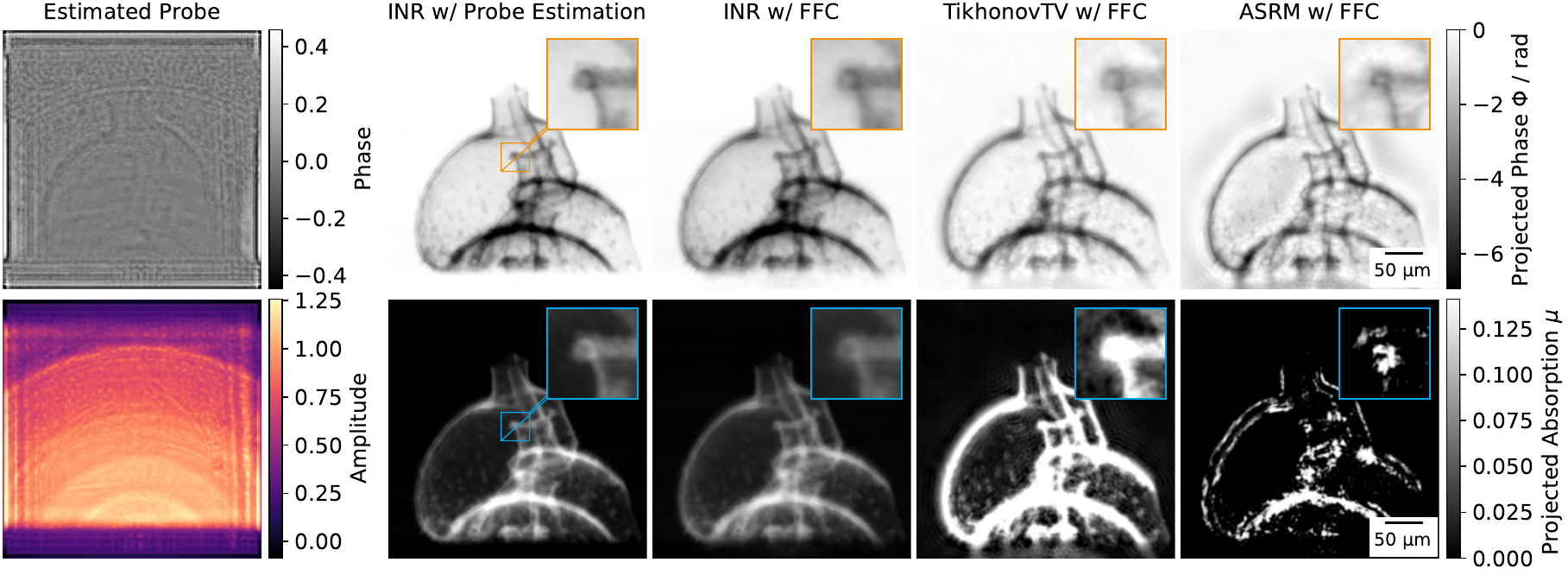}

    \caption{Probe (left) and projections reconstructed from experimental data of a foraminiferal test measured with a Fresnel zone plate.
    The probe's amplitude is plausible, while its phase shows slight imprints of the object, which are hard to circumvent in this joint optimization scheme.\\
    Compared to TikhonovTV and ASRM, the INR-based reconstructions do not suffer from artifacts, with the INR with probe estimation showing the sharpest edges.
    }
    \label{fig:fora-proj}
\end{figure}
\begin{figure}
    \centering
    % Row 1
    \includegraphics[width=\textwidth]{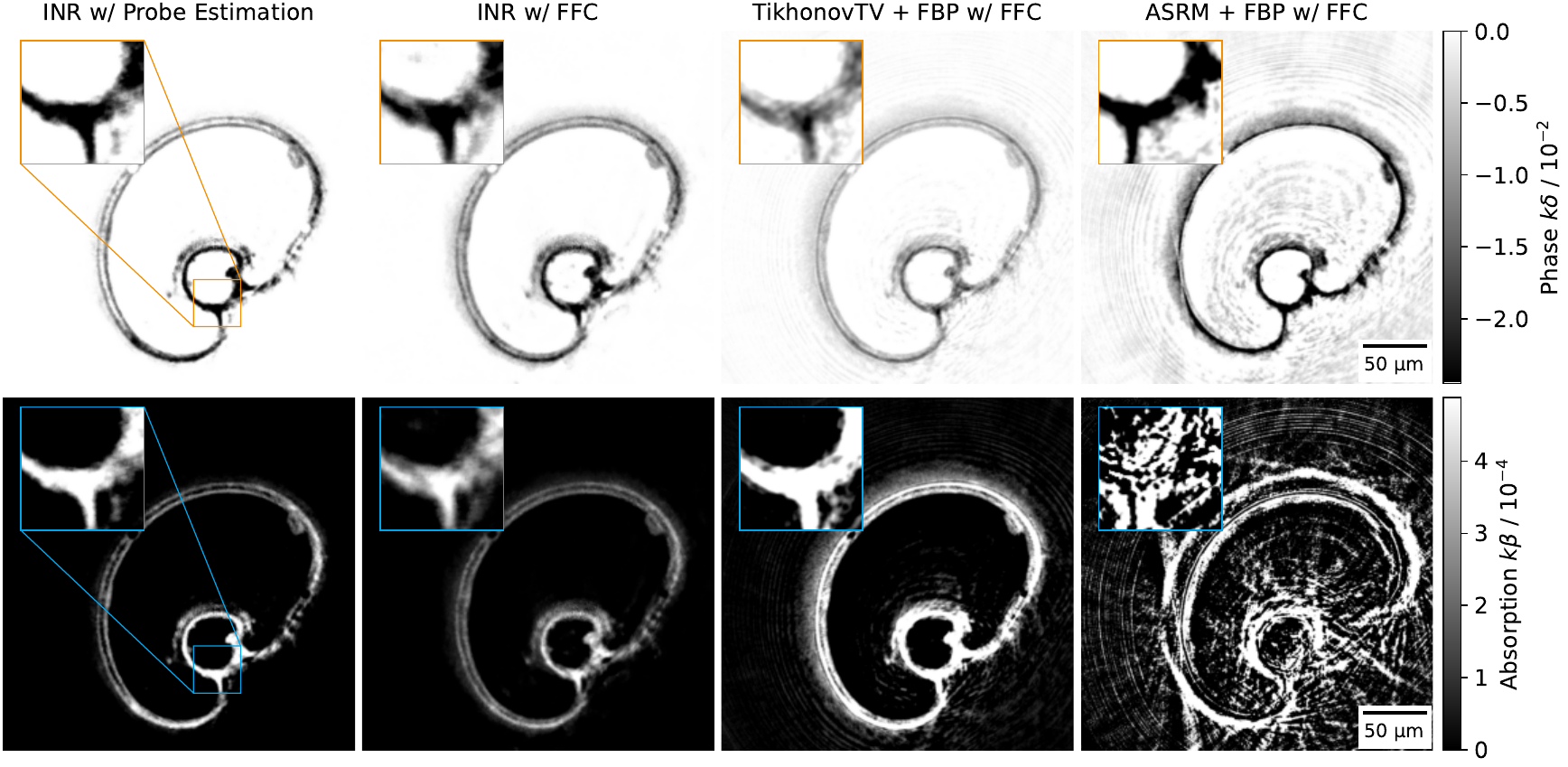}

    \caption{Center slices reconstructed from experimental data of a foraminiferal test measured with a Fresnel zone plate.
    Both two-step approaches show artifacts which are not present in the 3D consistent INR-based approaches.
    The probe estimation enables the INR to reconstruct sharper edges.}
    \label{fig:fora-sli}
\end{figure}
Across the visualizations in \cref{fig:fora-proj,fig:fora-sli} we see high-quality reconstructions of the INR-based approaches.
Where the X-rays pass through the walls of the test perpendicularly a large smooth region in the projections occurs (\cref{fig:fora-proj}).
These low frequencies are known to be hard to reconstruct \cite{doraArtifactsuppressingReconstructionStrongly2024} and can only be compensated by regularization.
This regularization can lead to background artifacts as present in the ASRM reconstruction.
Comparing the INR-based reconstructions, the one with probe estimation yields slightly sharper edges, but as the assumptions underlying the flat-field correction are nearly satisfied, the difference is rather small.
In comparison to previous work \cite[Figs. 2-3]{gruenXRayNearFieldHolotomography2026}, the object is more clearly separated from the background and the absorption looks more realistic.
We attribute this to the improved regularization \cref{eq:db_regularization} and multi-scale optimization scheme used here, which additionally speeds up the training by over 60\%. 
The probe reconstruction, see \cref{fig:fora-proj} on the left, returns a plausible amplitude, which minimizes the probe part of the loss, see \cref{eq:DF_probe}.
The phase shows slight imprints of the object, which are hard to circumvent in this joint optimization scheme: penalizing the \( L_{1} \) norm of the object’s phase pushes its rotationally invariant part into the probe.
The slices in \cref{fig:fora-sli} show walls with sharp edges that are best pronounced in our two reconstructions.
The background includes artifacts in both two-step approaches possibly originating from inconsistent projections.
The respective absorption is either obtained by scaling the phase (TikhonovTV) or dominated by artifacts (ASRM) and therefore carries no additional information.\\
The \( 2048^3 \) voxels obtained by this reconstruction need \qty{128}{\gibi\byte} storage, while the INR parameters can be saved in \qty{377}{\mega\byte}.
This leads to a compression of over \qty{99}{\%}.

\subsection{Tusk} \label{subsec:tusk}
This sample is a small part of an ivory tusk of an African savannah elephant.
The corresponding dataset was acquired during a near-field ptychography experiment \cite{wirtensohnFastPtychographicNearField2026}, i.e. it consists of 16 holotomographic datasets, where the sample is shifted differently in each of them.
We only use one of these positions, but can use a ptychographic reconstruction based on the complete dataset as a reference, which is complemented by a retrieved probe.
This probe will be used as an initialization in one INR-based setup, while we also investigate to which extent we can reconstruct the probe from the holotomographic and empty measurements alone.\\
The previously shown two-step approaches cannot model the probe, which leads to severe problems in the subsequent reconstructions.
Hence, we only compare the INR-based reconstructions to ptychotomographic ones.
But for completeness, reconstructions on flat-field corrected data can be found in \cref{subsec:ffc_reco_tusk}.

\subsubsection{Experiment} \label{subsubsec:tusk_experiment}
The experiment used the geometry described in \cref{fig:beam} where the beam is focused with CRLs consisting of 20 individual diamond lenses, allowing for a high flux \cite{wangDiamondXrayLens2025}.
A diamond modulator was placed in the beam to structure the illumination.
It was fabricated by laser ablation in a diamond membrane and consists of holes with a diameter of \qty{4}{\um} arranged in a random pattern.
The resulting illumination is structured more strongly than the one applied in the synthetic data (\cref{fig:syn-measurements}), making the flat-field correction infeasible.\\
The measurements were conducted at an X-ray energy of \qty{17}{keV} with a $z_{01}$ of \qty{33}{cm} and a $z_{02}$ of \qty{19.59}{m}, yielding a magnification of \num{59.4}.
The reconstructions were performed on $2\times 2$ binned data (the unbinned pixel size is \qty{6.5}{\um}) which gives a Fresnel number of \num{2.026e-3}.
The tomographic measurements were conducted on a set of \num{810} angles between \( 0 \) and \( \pi \).

\subsubsection{Results} \label{subsubsec:tusk_results}
\begin{figure}
    \centering
    \includegraphics[width=0.85\textwidth]{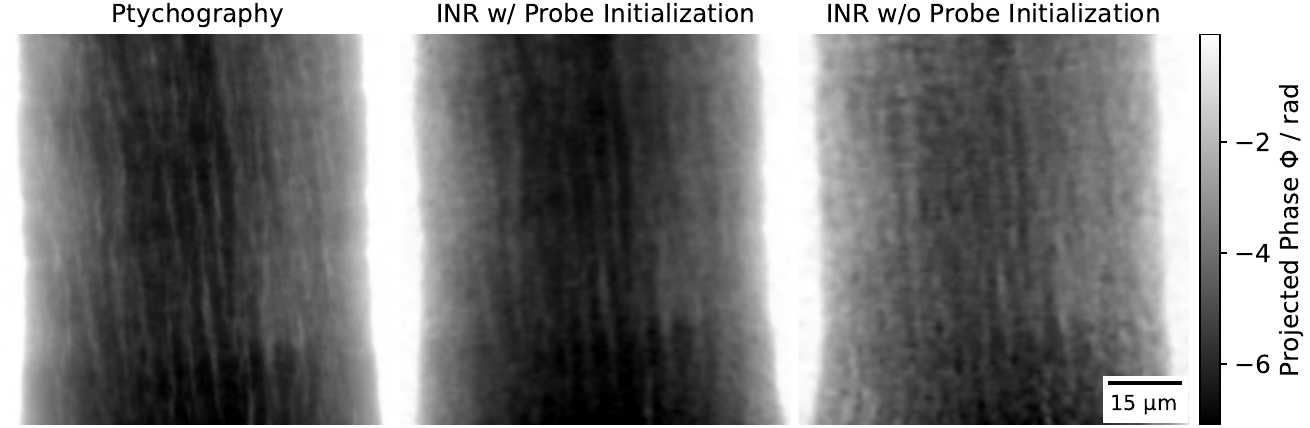}
    \caption{Projections reconstructed from experimental data of a measured tusk sample with CRLs.
    The reference reconstruction is obtained via near-field ptychography.
    The INR's probe estimation is initialized from the near-field ptychographic reconstruction (center) or is based only on the holotomographic dataset (right).\\
  The vertical lines are most pronounced in the ptychographic reference, which is based on 16 times as much data as the INR-based reconstructions.
  Initializing the probe helps the INR-based reconstruction to be less blurry and hence come closer to the ptychographic reconstruction.}
    \label{fig:tusk-proj}
\end{figure}

\begin{figure}
    \centering
    \includegraphics[width=0.85\textwidth]{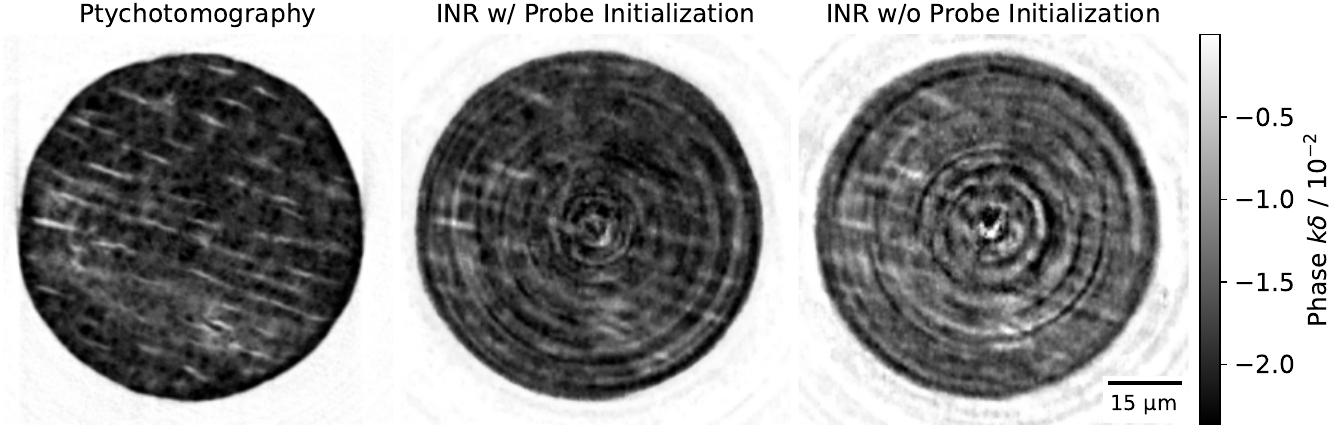}
    \caption{Slices reconstructed from experimental data of a measured tusk sample with CRLs.
    The reference reconstruction is obtained via near-field ptychotomography.
    The INR's probe estimation is initialized from the near-field ptychographic reconstruction (center) or is based only on the holotomographic dataset (right).\\
    Both INR-based reconstructions show some ring artifacts, which are less pronounced for the reconstruction with probe initialization (center).
    }
    \label{fig:tusk-sli}
\end{figure}

\begin{figure}
    \centering
    % Row 1
    \includegraphics[width=\textwidth]{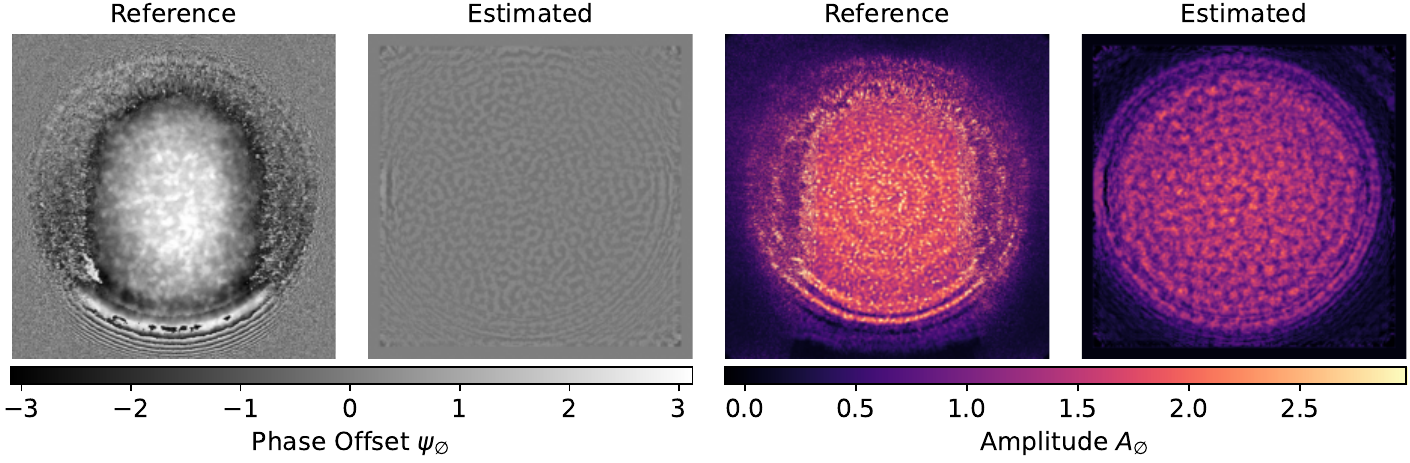}
    \caption{Illuminations reconstructed from experimental data of a tusk sample with CRLs.
    The reference reconstruction is obtained via near-field ptychography.
    Our probe estimation is based on the holotomographic scan and empty measurements alone, with the amplitude initialized from backpropagated empty measurements.
    The reference phase shows an imprint of the sample's support, because the illumination can be retrieved only where the scanning positions overlap.
    Our estimated phase stays close to its zero initialization, while the estimated amplitude recovers the circular support of the reference.}
    \label{fig:tusk-probe}
\end{figure}

\cref{fig:tusk-sli,fig:tusk-proj} show the reconstructed projections and slices.
Here we focus on the ability of our INR-based approach to reconstruct the probe depending on the initialization and how this affects the reconstructed 3D objects.\\
When looking at the projections in \cref{fig:tusk-proj} we see vertical lines, originating from the tubules in the sample.
Qualitatively they differ and are most clearly pronounced in the ptychographic reconstruction, which was obtained using 16 times more data than the INR-based approaches.
The rightmost reconstruction, where the probe was optimized only from the measurement data, is blurry and therefore partly loses these details.
When using the optimized probe from a ptychographic reconstruction as the initialization for the INR framework, as done in the middle column of \cref{fig:tusk-proj}, the reconstruction quality clearly improves.
Such an initialization is usually not available in holotomographic experiments and requires at least a ptychographic reconstruction for one projection.\\
Using the slices in \cref{fig:tusk-sli} to get a better impression of the interior of the reconstructed samples, we see that there are ring artifacts in both INR-based reconstructions, which presumably only disappear when using several of the 16 datasets.
The dominant features are visible, but not as clearly as in the ptychotomographic reconstruction.\\
In \cref{fig:tusk-probe} we see the probe reconstructions obtained by the ptychographic reference experiment and the estimations from our approach initialized with the empty measurements.
The reference probe reconstructions show an imprint of the sample's support as this is the part where the illumination can be retrieved due to the overlaps of different scanning positions.
The visible discontinuities in the phase offset (leftmost image) are not present when considering \( \exp(-\mathrm{i}\psi_\emptyset) \).
As for the synthetic data (\cref{fig:syn-probe-reco}), our framework is able to minimize the loss (especially \( \mathrm{D}_\mathrm{Probe} \) \cref{eq:DF_probe}) by finding a suitable \( A_\emptyset \), while the phase offset hardly changes compared to the initialization.
The reconstructed projections and slices in \cref{fig:tusk-proj,fig:tusk-sli} underline the need for an accurate starting value for the probe optimization.
The reconstruction of a single projection from the ptychographic measurements takes \qty{1.25}{\min} on an NVIDIA A100 GPU, yielding over \qty{16}{\hour} for the whole dataset.
In comparison, the INR-based reconstructions take \qty{2.5}{\hour} on a single NVIDIA RTX PRO 6000 GPU, which is more powerful than an NVIDIA A100 GPU.\\ 
The reconstructed volume of \( 1024^3 \) voxels needs \qty{16}{\gibi\byte} of memory, while the INR parameters can be stored in \qty{142}{\mega\byte}, yielding a compression of \qty{99}{\%}.

%% file: chapters/05_conclusions.tex
\section{Conclusions} \label{sec:conclusion}
With this work, we introduced an INR-based framework with physical illumination modeling, which jointly solves the tomographic phase retrieval problem in the near-field regime.
Our approach enables memory efficient computation and compression of the result while being 3D consistent and therefore offering better reconstructions.
In addition to prior work \cite{gruenXRayNearFieldHolotomography2026}, we included an improved regularization softly coupling the phase-shifting and absorbing properties of the object.
Furthermore, the optimization moved to a multi-scale approach, reducing the computation time compared to previous work by over 60\% \cite{gruenXRayNearFieldHolotomography2026} and making the optimization more robust.\\
We provide a demonstration of our framework on three different samples, highlighting the variability of the approach and benefits of physical modeling of the illumination.
\begin{itemize}
  \item On the synthetic sample our method reaches PSNRs above 30~dB while the two-step approaches based on flat-field correction have a PSNR of 25~dB at best, see \cref{tab:syn-metrics-3D}, which also shows the benefit of the improved regularization.
  When including structured illumination in the simulations, the results show benefits of physical probe modeling compared to the established flat-field correction.
  \item For the biological foraminiferal sample the results show superior 3D consistency and the sharpest edges.
The two-step approaches suffer from artifacts.
The INR-based reconstruction gets visually more appealing when utilizing our framework's probe estimation compared to the one based on flat-field correction.
 \item The tusk sample shows the dependency on the initialization when it comes to probe estimation compared to a near-field ptychography reconstruction, which uses 16 times as much data and takes over 16 hours to reconstruct on a single GPU compared to 2.5 hours for our approach.
 Initialized by the probe recovered in the ptychographic reconstruction, our INR-based approach was able to recover the sample with good quality.\\
 On the experimental side, we demonstrated the application of diamond CRLs
for full-field imaging in the setting of near-field holotomography. The
probe estimation allows us to account for residual aberrations in the
illumination and thus makes it possible to make full use of these highly efficient optics.
\end{itemize}
To robustly recover the probe, the redundancy from rotating the sample seems insufficient compared to the shifts used in ptychographic experiments, so the estimated phase offset strongly depends on the initialization.
From the empty measurements, we get an initial amplitude by backpropagating them to the object plane, whereas the phase offset cannot be initialized similarly and therefore starts from an array of zeros.
To recover the probe fully from the holotomographic data, it might be required to include shifts in the measurements, i.e. changing the experimental design as demonstrated in \cite{nikitinXrayNanoholotomographyReconstruction2024} for measurements at four distances.
The conditions for reliable probe estimation in fast single-distance experiments remain subject to further research.
Another approach might be a pre-characterization of the illumination by conducting ptychographic measurements before the holotomographic scan to obtain an initialization.
Overall, the approach delivers high-quality reconstructions while being adaptive to computational resources and allowing for compression of the 3D volume by over 95\%.
The advent of fourth-generation light sources such as PETRA~IV requires storage efficiency due to faster data acquisition.
In-situ measurements, for instance, benefit from end-to-end reconstruction approaches such as ours.

%% file: chapters/06_appendix.tex
\section*{Appendix} \label[appendix]{sec:appendix}

\section{Synthetic Experiment} \label[appendix]{subsec:app_synthetic}
The synthetic experiment uses a sample which is composed of 62 elliptical cylinders, cones, ellipsoids, Gaussians and paraboloids of different sizes. To have different refractive indices and not rely on single materials, each object consists of one material of silver (Ag), gold (Au), copper (Cu), iron (Fe), or magnesium (Mg), which vary in their \( \frac{\delta}{\beta} \)-ratios \cref{eq:refr_idx}.
The object's orientations and distributions in space are random.\\
The projections for \( 400 \) angles \( \varphi_i \in [0, \pi) \) are calculated using the tomosipo Python package \cite{hendriksenTomosipoFastFlexible2021} and then propagated according to \cref{eq:propagation} and \cref{eq:measurement}.\\
The probe used for the structured illumination was obtained in experiments using diamond CRLs without a modulator.

\section{Details on the Regularization} \label[appendix]{subsec:details_regularization}
The grid-free representation offers new possibilities to apply variational regularization in the loss.\\
As the forward operator contains a line integral obtained by summation \cref{eq:exit_wave}, we can either regularize directly at the INR's evaluation (on points in 3D space) or on the projections.
We found that a TV-regularization along the X-ray beam, i.e.
on the line of points, suppressed some artifacts in both the phase and the absorption.
The regularizer coupling \( \delta \) and \( \beta \) was also applied to the points to maximize its efficiency.\\
Furthermore we applied TV-regularization on the projections of \( \delta \) and \( \beta \) and partly an \( L_{1} \) penalty term on the projected phase, to eliminate phase offsets.
But as these were also effectively suppressed by \( R_{\delta,\beta} \) \cref{eq:db_regularization}, this was not substantial.
The bias introduced by all these regularizers apart from \( R_ {\delta,\beta} \) has to be evaluated carefully and for high-quality data, the best reconstructions were achieved with only \( R_{\delta,\beta} \) in the loss function \cref{eq:loss_fct}.\\
When doing multi-scale reconstructions, the noise level is smaller on downsampled data due to averaging effects.
This was reflected in the regularization parameters, which were roughly doubled when we went to a finer resolution (i.e.
one pixel was split into four).

\section{Two-Step Reconstructions on Flat-Field Corrected Data for the Tusk Sample} \label[appendix]{subsec:ffc_reco_tusk}
\begin{figure}
    \centering
    \includegraphics[width=0.9\textwidth]{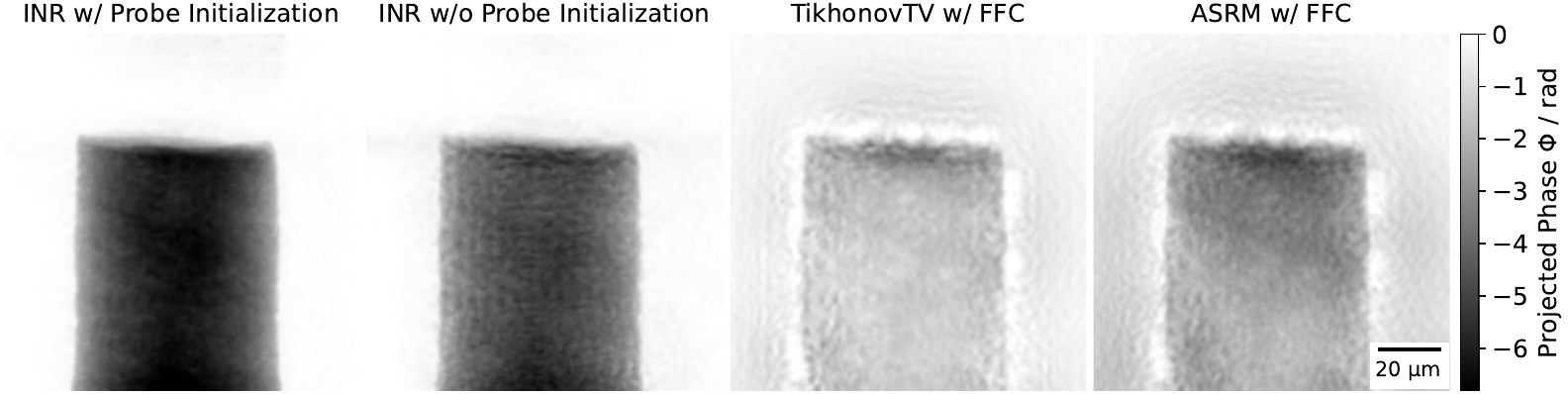}
    \caption{Projections reconstructed from experimental data of a measured tusk sample with CRLs.
    The comparison includes two INR-based approaches that get a probe initialization from near-field ptychography measurements (first column) or estimate the probe based on the holotomography data (second column).
    The two-step approaches on the right reconstruct on flat-field corrected data, which introduces strong artifacts in the projections.}
    \label{fig:tusk-proj-app}
\end{figure}
\begin{figure}
    \centering
    \includegraphics[width=0.9\textwidth]{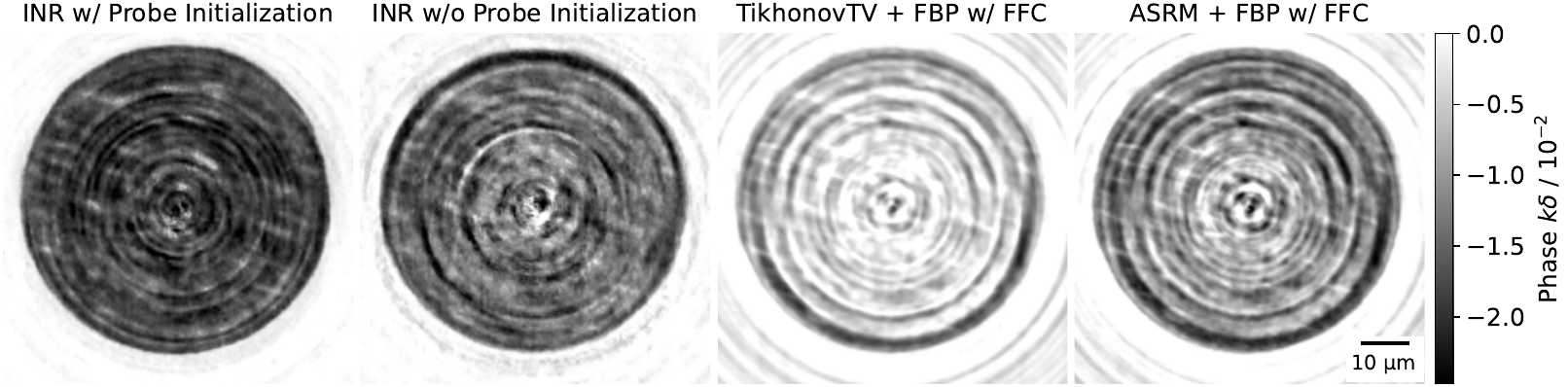}
    \caption{Slices reconstructed from experimental data of a measured tusk sample with CRLs.
    The comparison includes two INR-based approaches that get a probe initialization from near-field ptychography measurements (first column) or estimate the probe based on the holotomography data (second column).
    The two-step approaches on the right reconstruct on flat-field corrected data, which introduces strong artifacts and inconsistent projections that dominate the slices.
    }
    \label{fig:tusk-sli-app}
\end{figure}
We provide further reference reconstructions to show how the empty-beam correction potentially corrupts the reconstructions.
We see strong benefits of including the probe in the forward model, which enables other experimental setups.
Regarding the reconstruction times we have \qty{0.12}{\s} per projection for TikhonovTV, \qty{25}{\s} per projection for ASRM, leading to a total time of  \qty{2}{\min} for TikhonovTV and \qty{5.6}{\hour} for ASRM on a single NVIDIA RTX PRO 6000 GPU.
The INR-based reconstructions took around \qty{2.5}{\hour} on the same hardware.